\documentclass[prb, twocolumn, superscriptaddress, nofootinbib]{revtex4-2}
\usepackage{amssymb}
\usepackage{bbold}
\usepackage{hyperref}
\hypersetup{plainpages=false,colorlinks=true,linkcolor=blue, citecolor=blue, urlcolor=blue}
\usepackage{graphicx}
\usepackage{amsmath}
\usepackage{float}
\usepackage{placeins}
\usepackage[svgnames]{xcolor}

\newcommand\Sigmav{\mathbf{\Sigma}}
\newcommand\Gammav{\mathbf{\Gamma}}
\newcommand\Gv{\mathbf{G}}
\newcommand\tv{\mathbf{t}}
\newcommand\kv{\mathbf{k}}
\newcommand\kvt{\tilde{\mathbf{k}}}
\newcommand\rv{\mathbf{r}}
\newcommand\up{\uparrow}
\newcommand\dw{\downarrow}
\newcommand\dn{\downarrow}
\newcommand\cud{$3d_{x^2-y^2}$}

\begin{document}
\title{Effect of the oxygen Coulomb repulsion on $d$-wave superconductivity in the three-band Hubbard model}

\author{Abhishek Kumar}
\affiliation{Department of Physics, Indian Institute of Technology (IIT) Jammu, Jagti, Jammu and Kashmir, India}
\author{David S\'en\'echal}
\affiliation{D\'epartement de Physique, RQMP \& Institut Quantique, Universit\'e de Sherbrooke, Qu\'ebec, Canada J1K 2R1}

\begin{abstract}
The three-band Hubbard (Emery) model is the minimal microscopic description of the CuO$_2$ planes of the cuprates. In most quantum cluster studies of this model, the Coulomb repulsion $U_p$ on the oxygen $2p$ orbitals is neglected, on the grounds that oxygen orbitals are nearly filled. We assess this approximation by computing the $d$-wave superconducting order parameter, the distribution of holes between copper and oxygen orbitals, an effective superexchange $J$ estimated both from the antiferromagnetic susceptibility and from the triplet-singlet gap of the impurity model, and the orbital-resolved density of states, as a function of hole doping $x$ and for $0\le U_p\le 6$, using cluster dynamical mean-field theory with an exact-diagonalization solver. We find that the superconducting dome is remarkably robust: its underdoped side and its maximum are essentially independent of $U_p$, while its overdoped end is pushed to slightly higher doping as $U_p$ increases. Increasing $U_p$ transfers holes from copper to oxygen at fixed doping, and slightly enhances $J$. The single-particle spectrum is almost unaffected. These results support the neglect of $U_p$ in qualitative studies of cuprate superconductivity, while indicating where quantitative corrections are expected.
\end{abstract}

\maketitle
\section{Introduction}

The parent compounds of the high-temperature cuprate superconductors are charge-transfer insulators~\cite{zaanen1985band}: the lowest-energy charge excitations move a hole from a copper \cud\ orbital to the neighboring oxygen $2p$ orbitals, rather than between copper sites. The minimal model capturing this physics is the three-band Hubbard model, or Emery model~\cite{emery1987theory,varma1987charge}, which retains one Cu \cud\ orbital and two O $2p_\sigma$ orbitals per unit cell. Although it is often reduced to an effective one-band model through the Zhang--Rice construction~\cite{zhang1988effective}, a number of experimental trends---in particular the correlation between the oxygen hole content and the maximum critical temperature revealed by NMR~\cite{rybicki2016perspective}---call for a description that keeps the oxygen orbitals explicitly.

Quantum cluster methods such as cluster dynamical mean-field theory (CDMFT)~\cite{kotliar2001cellular,maier2005quantum,tremblayPseudogapHightemperatureSuperconductivity2006} have established that the three-band model hosts $d$-wave superconductivity in the hole-doped regime, and have related its strength to the charge-transfer gap and to the Cu--O covalency~\cite{weber2012scaling,fratino2016pseudogap,kowalski2021oxygen,dash2019pseudogap}. In these studies, the on-site repulsion $U_p$ on oxygen is generally neglected. The rationale is that the oxygen orbitals are close to full occupancy, so that double occupancy of oxygen \emph{holes} is rare; moreover, neglecting $U_p$ allows the oxygen orbitals to be treated as a non-interacting environment of the correlated copper orbitals, which considerably reduces the computational cost. Yet \textit{ab initio} estimates place $U_p$ in the range of several eV~\cite{hybertsen1989calculation}, comparable to the charge-transfer energy, and the oxygen hole content increases markedly upon doping. Whether a finite $U_p$ modifies the superconducting phase is therefore a legitimate question.

The question also has a broader methodological relevance. In combinations of density-functional theory and dynamical mean-field theory (DFT+DMFT)~\cite{kotliar2006electronic, bacq-labreuil2025}, local interactions are retained only within a correlated subspace, usually made of the partially filled $d$ or $f$ orbitals; the other orbitals that emerge from DFT, in particular ligand orbitals that are nearly filled (or nearly empty), are treated as uncorrelated, their interactions being taken into account at most at the static mean-field level through the DFT potential and the double-counting correction. The present study provides a controlled test of this practice in a minimal setting: the oxygen orbitals of the Emery model are nearly filled, and we compare the results obtained by treating their local interaction fully, within the same quantum cluster method, with those obtained by retaining only its mean-field part.

In this paper, we address this question systematically. We include the oxygen orbitals in the CDMFT impurity cluster, so that a finite $U_p$ can be treated on the same footing as the copper repulsion $U_d$, and we follow the evolution of the superconducting order parameter, of the orbital occupations, of an effective exchange coupling and of the density of states as $U_p$ is varied from 0 to 6 (the energy unit is set by the  O$_x$-O$_y$ hopping $t_{pp}=1$).
These are realistic values; for instance, 
The CRPA estimate for $\rm La_2CuO_4$ from Ref.~\cite{hybertsen1989calculation}, is $U_p/t_{pp} = 4/0.65 \approx 6.1$ and $U_d/t_{pp} = 10.5/0.65 \approx 16 $.
In this study we neglect the effect of the intersite repulsion $V_{pd}$ between oxygens and copper orbitals ($V_{pd}/U_p\approx 0.3$ in Ref.~\cite{hybertsen1989calculation}), although it is important in the study of nematicity.\cite{kumar2025a}

We conclude that $U_p$ has very little effect beyond its mean-field (Hartree) contribution, which is embodied in a dressed value $\tilde\epsilon_p$ of the oxygen orbital energy. This is because the oxygen orbitals are almost filled and hence allow little fluctuation of their occupation: although $U_p$ suppresses a substantial fraction (up to about 40\%) of the double hole occupancy of the oxygen orbitals, the number of oxygen holes is so small that this has little consequence. The effect of $U_p$ grows with hole doping, as the oxygen orbitals are progressively emptied, but remains small over the whole superconducting dome.

The paper is organized as follows. Section~\ref{sec:model} presents the model and the method. Section~\ref{sec:results} presents our results, and Sec.~\ref{sec:conclusion} concludes.

\section{Model and method}\label{sec:model}

\subsection{The three-band Hubbard model}

We consider the Hamiltonian
\begin{equation}\label{eq:H}
H = H_0 + U_d\sum_i n^{(d)}_{i\up}n^{(d)}_{i\dw} + U_p\sum_{j} n^{(p)}_{j\up}n^{(p)}_{j\dw}
\end{equation}
where $i$ runs over copper sites, $j$ over oxygen sites, and $n^{(d)}_{i\sigma}$ ($n^{(p)}_{j\sigma}$) is the number of electrons of spin $\sigma$ in the \cud\ orbital at site $i$ (the $2p_\sigma$ orbital at site $j$). The non-interacting part $H_0$ is expressed in momentum space as
\begin{widetext}
\begin{equation}\label{eq:H0}
H_0(\kv) = \begin{pmatrix}
\epsilon_d-\mu & t_{pd}(1-e^{-ik_x}) & t_{pd}(1-e^{-ik_y})\\
t_{pd}(1-e^{ik_x}) & \epsilon_p -\mu + 2t_{pp'}\cos k_x & t_{pp}(1-e^{ik_x})(1-e^{-ik_y}) \\
t_{pd}(1-e^{ik_y}) & t_{pp}(1-e^{-ik_x})(1-e^{ik_y}) & \epsilon_p -\mu + 2t_{pp'}\cos k_y
\end{pmatrix}
\end{equation}
\end{widetext}
in the basis $(d_\kv, p_{x,\kv}, p_{y,\kv})$, where $\epsilon_d$ and $\epsilon_p$ are the orbital energies, $t_{pd}$ the Cu--O hopping, $t_{pp}$ the nearest-neighbor O--O hopping and $t_{pp'}$ the O--O hopping across a copper site. We use
\begin{align}\label{eq:params}
&t_{pp}=1~,~t_{pp'}=0.2~,~t_{pd}=2.1~,~ \notag\\ &\epsilon_d=0~,~\tilde\epsilon_p=2.5~,~U_d=14
\end{align}
The hopping amplitudes and the dressed oxygen orbital energy $\tilde\epsilon_p$ (defined in Sec.~\ref{sec:double_counting}) are those obtained from \textit{ab initio} calculations for Bi$_2$Sr$_2$CaCu$_2$O$_{8+\delta}$ by Weber \textit{et al.}~\cite{weber2012scaling}, also used in Refs.~\cite{dash2019pseudogap, kumar2025a}; energies are expressed in units of $t_{pp}$. The oxygen repulsion $U_p$ is varied from 0 to 6.

\subsection{Bare and dressed oxygen orbital energy}\label{sec:double_counting}

Turning on $U_p$ while keeping all other parameters fixed would mix two distinct effects. The first is a static, mean-field shift of the oxygen orbital energy, which modifies the charge-transfer energy $\epsilon_p-\epsilon_d$; it is well known that the latter strongly affects superconductivity in this model~\cite{weber2012scaling,kowalski2021oxygen}, and this effect would dominate any comparison between different values of $U_p$. The second is the effect of $U_p$ beyond mean-field, i.e., the correlations induced by the local repulsion on the oxygen orbitals, which is what we wish to isolate.

To separate the two, we distinguish the \emph{bare} orbital energy $\epsilon_p$, which is the parameter appearing in the Hamiltonian~\eqref{eq:H0} and used in the computations, from a \emph{dressed} orbital energy $\tilde\epsilon_p$, obtained from the bare one by treating the oxygen repulsion in the Hartree approximation:
\begin{equation}\label{eq:dressed}
\tilde\epsilon_p = \epsilon_p + U_p\langle n^{(p)}_{j\sigma}\rangle = \epsilon_p + \tfrac12 U_p n_p~.
\end{equation}
Here $n_p$ is the electron density on each oxygen orbital, computed self-consistently: it is obtained from the lattice Green function via Eq.~\eqref{eq:average} and updated at every CDMFT iteration, together with the bath parameters. All the results presented below are obtained with the same dressed value $\tilde\epsilon_p$, the bare value being adjusted at each iteration as $\epsilon_p=\tilde\epsilon_p-\frac12 U_pn_p$, using the current value of $n_p$. At convergence, $n_p$ and $\epsilon_p$ are thus mutually consistent for each value of $U_p$ and of the doping. At $U_p=0$, both values coincide. In this way, the mean-field effect of $U_p$ is the same for all curves, and the differences between them reflect only the effect of $U_p$ beyond mean-field. This procedure is analogous to the double-counting correction used when combining density-functional theory with dynamical mean-field theory.

Hole doping $x$ is defined relative to one hole per unit cell:
\begin{equation}
1 + x = (2-n_d) + (4-2n_p)
\end{equation}
where $n_d$ is the electron density on the Cu orbital and $n_p$ that on each O orbital.

\subsection{Cluster dynamical mean-field theory}

In CDMFT~\cite{kotliar2001cellular,maier2005quantum,kancharla2008anomalous, tremblayPseudogapHightemperatureSuperconductivity2006}, the lattice is tiled into identical clusters and the environment of each cluster is replaced by a finite set of uncorrelated bath orbitals. The resulting Anderson impurity model is solved at zero temperature by exact diagonalization~\cite{caffarel1994exact}, which yields the cluster Green function $\Gv_c(\omega)$ and, through Dyson's equation,
\begin{equation}
\Gv_c(\omega)^{-1} = \omega - \tv_c - \Gammav(\omega) - \Sigmav(\omega)~,
\end{equation}
the cluster self-energy $\Sigmav(\omega)$. Here $\tv_c$ is the one-body matrix of the cluster and $\Gammav(\omega)$ the hybridization function with the bath. The lattice Green function is then approximated as
\begin{equation}
\Gv(\kvt,\omega)^{-1} = \omega - \tv(\kvt) - \Sigmav(\omega)
\end{equation}
where $\kvt$ belongs to the reduced Brillouin zone of the superlattice. The bath parameters are determined self-consistently by requiring that the local projection of $\Gv(\kvt,\omega)$ match $\Gv_c(\omega)$ as closely as possible.

\begin{figure}[!htp]
\centering
\includegraphics[width=0.65\columnwidth]{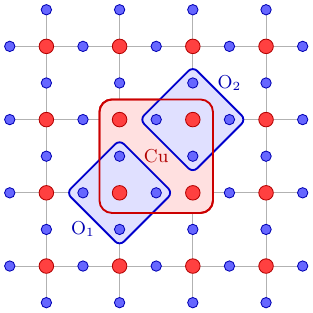}
\caption{The CuO$_2$ lattice, with copper (red) and oxygen (blue) orbitals, and the three four-site clusters used in CDMFT: a copper plaquette (Cu) and two oxygen clusters (O$_1$ and O$_2$), each surrounding a copper site. These three clusters, containing the 12 orbitals of a $2\times2$ supercell, tile the lattice by translations of the superlattice. The two oxygen clusters are described by the same impurity model.}
\label{fig:cluster}
\end{figure}

Since $U_p\neq 0$, the oxygen orbitals cannot be integrated out as a fixed hybridization function as in Refs.~\cite{fratino2016pseudogap,dash2019pseudogap}, and must be part of the impurity cluster and coupled to a bath of uncorrelated orbitals, like the copper orbitals.
Treating the 12 orbitals of a $2\times2$ CuO$_2$ supercell (4 Cu and 8 O) together with an adequate bath as a single impurity problem is beyond the reach of exact diagonalization. Instead, we tile the lattice with three four-site clusters, shown in Fig.~\ref{fig:cluster}: a plaquette of four copper sites, and two clusters of four oxygen sites, each made of the four oxygens surrounding a given copper site. The superlattice is generated by the vectors $(2,0)$ and $(0,2)$, in units of the Cu--Cu distance, and contains exactly one cluster of each kind per supercell. The two oxygen clusters are related by symmetry and are described by the same impurity model, so that only two distinct impurity problems (one for Cu, one for O) need to be solved at each CDMFT iteration. Each cluster, together with 8 uncorrelated bath orbitals, defines an impurity problem, and superconductivity is allowed through anomalous (pairing) hybridizations between the cluster sites and the bath orbitals. These impurity models are described in detail in Appendix~\ref{app:impurity}. For the Cu plaquette, the impurity model is the same as in Refs.~\cite{foley2019coexistence,stcyr2025,kowalski2021oxygen}. The only difference with Refs.~\cite{kowalski2021oxygen,stcyr2025} thus lies in the treatment of the oxygen orbitals, which here form impurity clusters of their own instead of being integrated out. Our results at $U_p=0$ can thus be compared directly with these earlier works.

The Nambu formalism is used throughout. Averages of one-body operators $\hat O$ are computed from the lattice Green function,
\begin{equation}\label{eq:average}
\langle\hat O\rangle = \oint\frac{d\omega}{2\pi}\int\frac{d^2\kvt}{(2\pi)^2}\,\mathrm{tr}\left[\mathbf{O}(\kvt)\Gv(\kvt,\omega)\right]~.
\end{equation}
The $d$-wave order parameter is the average of the nearest-neighbor Cu--Cu singlet pairing operator:
\begin{align}\label{eq:pairing}
\hat{\Delta}&=\sum_{\langle\rv\rv'\rangle_x }(d_{\rv\up}d_{\rv'\dn}-d_{\rv\dn}d_{\rv'\up})\notag\\
&~~ -\sum_{\langle\rv\rv'\rangle_y }(d_{\rv\up}d_{\rv'\dn}-d_{\rv\dn}d_{\rv'\up})+\mbox{H.c.}~~,
\end{align}
where $d_{\rv\sigma}$ annihilates an electron of spin $\sigma$ in the Cu orbital at site $\rv$.
$\langle\rv\rv'\rangle_{x,y}$ designates nearest-neighbor sites along the $x$ or $y$ axis.
All computations were performed with the \textsc{pyqcm} library~\cite{dionne2023pyqcm,pyqcm_code}.

\subsection{Effective exchange coupling}

To quantify the strength of antiferromagnetic correlations, we estimate an effective exchange coupling $J$ from the Cu impurity model (the $2\times2$ Cu plaquette and its bath) in two different ways, using the converged CDMFT solutions.

The first estimate follows Refs.~\cite{kyungPairing2009, senechalResilience2013, reymbaut2016antagonistic, kowalski2021oxygen}: we compute the antiferromagnetic dynamic susceptibility $\chi_{\rm AF}(\omega)$ of the impurity model using the band Lanczos method. This provides a Lehmann representation of $\chi_{\rm AF}(\omega)$, and we identify $J$ as the location of the lowest prominent pole of that representation.

The second estimate is the triplet-singlet gap of the impurity model, $E_0(S_z=1)-E_0(S_z=0)$, where $E_0(S_z)$ is the ground-state energy in the sector of total spin projection $S_z$, computed with the same bath parameters in both sectors. This adapts to the impurity model the standard definition of $J$ as the singlet--triplet splitting of a small cluster of the three-band model~\cite{eskes1993superexchange, hybertsen1990renormalization}. 
For an isolated four-site Heisenberg plaquette, the two estimates would coincide and be equal to $J$. In the impurity model, however, charge fluctuations, the bath, and the presence of doped holes make neither of them exactly equal to an exchange constant, and there is no guarantee that they agree. They should rather be regarded as two measures of the same energy scale, whose trends with $U_p$ and doping are meaningful, but not their precise values.

\section{Results}\label{sec:results}

\subsection{Superconducting order parameter}

\begin{figure}[!htp]
\centering
\includegraphics[width=\columnwidth]{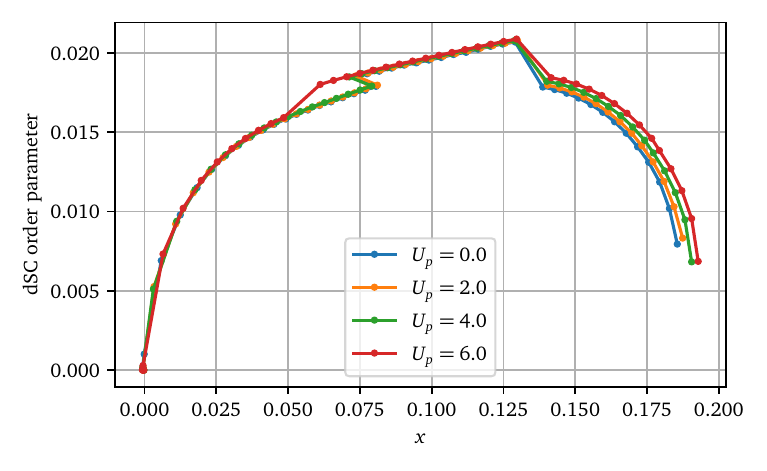}
\caption{$d$-wave superconducting order parameter as a function of hole doping $x$, for values of the oxygen repulsion $U_p$ ranging from 0 to 6.}
\label{fig:OP}
\end{figure}

Figure~\ref{fig:OP} shows the $d$-wave order parameter as a function of hole doping $x$ for $U_p=0$, 2, 4 and 6. The overall shape is the familiar dome: the order parameter rises steeply from zero at $x=0$, reaches a maximum of about 0.021 near $x\approx 0.13$, and decreases to zero in the overdoped regime. Two discontinuities are visible on all curves, near $x\approx 0.06$--$0.08$ and just above the maximum, between $x\approx 0.13$ and $0.14$. These were also observed in Ref.~\cite{stcyr2025}. The larger of these is systematically observed in the Emery model~\cite{dash2019pseudogap,kowalski2021oxygen} and is believed to be associated with the disappearance of the pseudogap.

The most striking feature of Fig.~\ref{fig:OP} is the insensitivity of the underdoped side to $U_p$: up to $x\approx 0.13$, all curves essentially coincide. In the overdoped regime, a larger $U_p$ yields a slightly larger order parameter at fixed doping, and the end of the dome moves from $x\approx 0.19$ at $U_p=0$ to $x\approx 0.20$ at $U_p=6$. The influence of $U_p$ thus grows with doping, as expected since the oxygen hole density, and hence the probability of double hole occupancy on oxygen, increases with $x$.

\begin{figure}[!htp]
\centering
\includegraphics[width=\columnwidth]{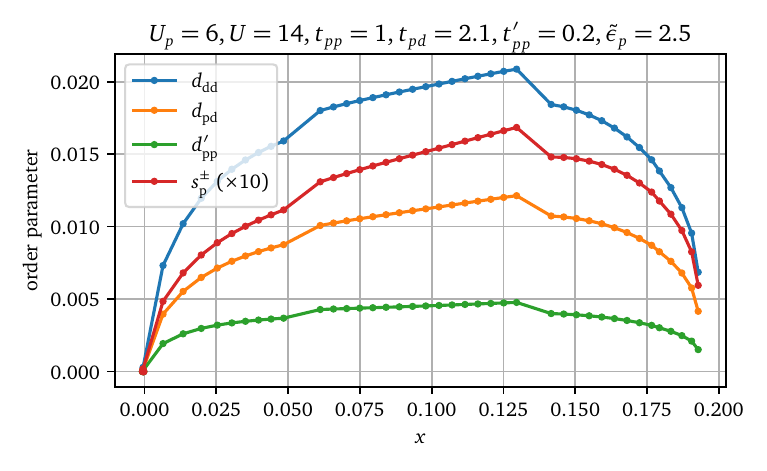}
\caption{Components of the superconducting order parameter belonging to the $B_1$ ($d_{x^2-y^2}$) representation of $C_{4v}$, as a function of hole doping $x$, for $U_p=6$: nearest-neighbor Cu--Cu pairing $d_{dd}$ (the quantity shown in Fig.~\ref{fig:OP}), nearest-neighbor Cu--O pairing $d_{pd}$, pairing $d'_{pp}$ between second-neighbor oxygens across a copper site, and local oxygen pairing $s^\pm_p$ (multiplied by 10). The results for other values of $U_p$ are very similar.}
\label{fig:SC_oxy}
\end{figure}

The order parameter of Eq.~\eqref{eq:pairing} only involves the copper orbitals. In the three-band model, however, pairing amplitudes also develop on the bonds involving oxygen orbitals. All the components that transform like $d_{x^2-y^2}$, i.e., according to the $B_1$ representation of the point group $C_{4v}$, are allowed to be nonzero in the $d$-wave state. Taking into account that the $p_x$ and $p_y$ orbitals are exchanged by a $90^\circ$ rotation, the shortest-range such components are:
(i) $d_{dd}$, the nearest-neighbor Cu--Cu singlet pairing of Eq.~\eqref{eq:pairing};
(ii) $d_{pd}$, the singlet pairing on the nearest-neighbor Cu--O bonds, with opposite signs on the Cu--O$_x$ and Cu--O$_y$ bonds;
(iii) $d'_{pp}$, the singlet pairing between second-neighbor oxygens across a copper site (O$_x$--O$_x$ along $x$ and O$_y$--O$_y$ along $y$), with opposite signs for the two kinds of bonds;
(iv) $s^\pm_p$, the local (on-site) pairing on the oxygen orbitals, $\sum_j\langle p_{j\uparrow}p_{j\downarrow}\rangle$, with opposite signs on O$_x$ and O$_y$ sites.
Although $s^\pm_p$ is local, it has $d_{x^2-y^2}$ symmetry because of the sign change between the two oxygen sublattices. These components are not imposed: they are computed from the lattice Green function [Eq.~\eqref{eq:average}], and they all receive a contribution from the anomalous self-energy of the Cu plaquette, which propagates to the oxygen orbitals through the Cu--O hybridization (a proximity effect). Those involving only oxygen orbitals receive in addition a contribution from the anomalous self-energy of the oxygen clusters, which originates from their anomalous bath parameters, determined self-consistently, and is nonzero only if $U_p\neq0$.

Figure~\ref{fig:SC_oxy} shows these four components as a function of doping for $U_p=6$. All four follow the same dome-shaped doping dependence, with the same discontinuities, as expected since they are components of a single order parameter. The Cu--Cu component $d_{dd}$ is the largest, but the Cu--O component $d_{pd}$ is substantial, about 60\% of $d_{dd}$ near the maximum of the dome. The second-neighbor oxygen component $d'_{pp}$ is about 20\% of $d_{dd}$, whereas the local oxygen component $s^\pm_p$ is very small, less than 5\% of $d_{dd}$, as expected since the on-site pairing of two holes on the same oxygen orbital requires its double occupancy by holes, which is very rare (Sec.~\ref{sec:DO}). Pairing is thus carried mostly by copper and by the Cu--O bonds, consistent with the picture of pairing between Zhang--Rice-like objects that extend over a copper site and its four oxygen neighbors. These components depend very little on $U_p$: the curves obtained for other values of $U_p$ are very similar to those of Fig.~\ref{fig:SC_oxy}. In particular, the local oxygen component $s^\pm_p$, which is the one most directly affected by $U_p$, is negligible in all cases.

\begin{figure}[!htp]
\centering
\includegraphics[width=\columnwidth]{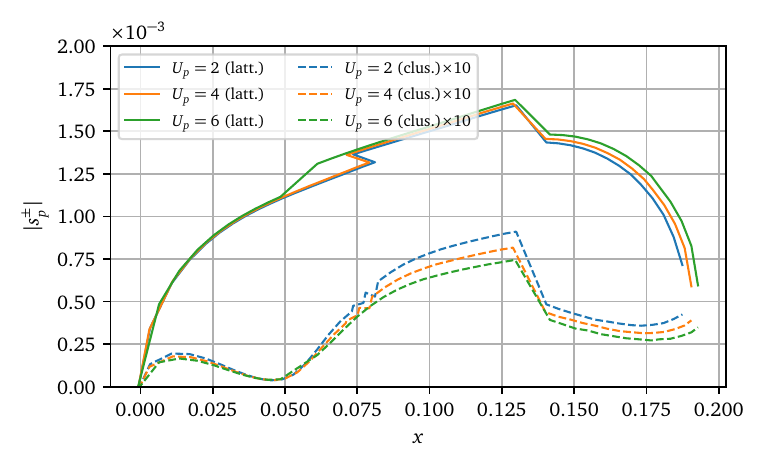}
\caption{Local oxygen pairing amplitude $s^\pm_p$ as a function of hole doping $x$, for $U_p=2$, 4 and 6. Solid lines: lattice average, computed from the lattice Green function [Eq.~\eqref{eq:average}]. Dashed lines: cluster average, computed in the ground state of the oxygen impurity model, multiplied by 10.}
\label{fig:Spm}
\end{figure}

The local oxygen pairing $s^\pm_p$ can be computed in two different ways, which are compared in Fig.~\ref{fig:Spm}. The \emph{lattice average} is obtained from the lattice Green function, via Eq.~\eqref{eq:average}, like all the other averages shown in this paper. The \emph{cluster average} is the expectation value of the same operator in the ground state of the oxygen impurity model, i.e., on the four oxygen sites of the cluster, coupled to their bath. The two would coincide if the CDMFT self-consistency were exact, but in practice they differ, since the lattice Green function is built from the self-energies of all clusters, whereas the oxygen impurity model only sees the rest of the lattice through its finite bath. The difference is especially important here, because all the Cu--O hopping terms connect different clusters: in the oxygen impurity model, the copper orbitals, and the pairing that develops on them, are represented only by the bath orbitals. As seen in Fig.~\ref{fig:Spm}, the cluster average is about 20 times smaller than the lattice average, and the two have opposite dependences on $U_p$: the cluster average decreases with $U_p$, whereas the lattice average increases slightly with $U_p$, like the main $d$-wave order parameter $d_{dd}$ (Fig.~\ref{fig:OP}). The decrease of the cluster average is the expected effect of $U_p$, which suppresses the double occupancy of oxygen orbitals by holes, and hence on-site pairing on oxygen. The lattice average, on the other hand, is dominated by a proximity effect: the anomalous self-energy of the copper orbitals feeds back, through the Cu--O hybridization, on the anomalous Green function of the oxygen orbitals, which therefore inherits the pairing of the copper orbitals and its dependence on $U_p$. The intrinsic suppression of local oxygen pairing by $U_p$, visible in the cluster average, is thus overwhelmed in the lattice by this proximity effect.

\subsection{Copper and oxygen occupations}\label{sec:occupations}

\begin{figure}[!htp]
\centering
\includegraphics[width=\columnwidth]{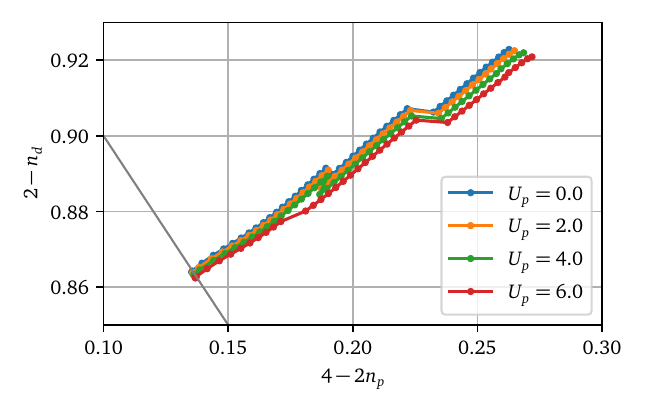}
\caption{Hole density on copper ($2-n_d$) versus hole density on oxygen ($4-2n_p$), for the same values of $U_p$ as in Fig.~\ref{fig:OP}. Each point corresponds to a different doping; doping increases from lower left to upper right.}
\label{fig:ndnp}
\end{figure}

Figure~\ref{fig:ndnp} shows how doped holes are shared between copper and oxygen orbitals. At low doping, about 86\% of the holes reside on copper, and both hole densities increase with doping, at a rate roughly twice as large on oxygen as on copper. This is the expected behavior of a doped charge-transfer insulator, in which doped holes go predominantly to oxygen~\cite{zhang1988effective,rybicki2016perspective}.

Since $(2-n_d)+(4-2n_p)=1+x$, points with equal doping lie on lines of slope $-1$ in Fig.~\ref{fig:ndnp}. The systematic shift of the curves to the right and downward with increasing $U_p$ therefore indicates that, at fixed doping, a larger $U_p$ \emph{increases} the hole content of the oxygen orbitals at the expense of copper. Since the Hartree shift of the oxygen level is absorbed in the fixed dressed value $\tilde\epsilon_p$ (Sec.~\ref{sec:double_counting}), this redistribution is an effect of $U_p$ beyond mean-field. Its sign makes sense since a larger $U_p$ will suppress double-occupancy of the oxygen orbitals and hence increase the number of oxygen holes.
According to the empirical correlation between oxygen hole content and $T_c$~\cite{rybicki2016perspective,kowalski2021oxygen}, such a redistribution would favor superconductivity, consistent with the slight extension of the dome in Fig.~\ref{fig:OP}. The discontinuities seen in Fig.~\ref{fig:OP} also appear here as jumps in the orbital occupations, near $2-n_d\approx 0.88$--$0.89$ and $0.905$.

\subsection{Oxygen double occupancy}\label{sec:DO}

\begin{figure}[!htp]
\centering
\includegraphics[width=\columnwidth]{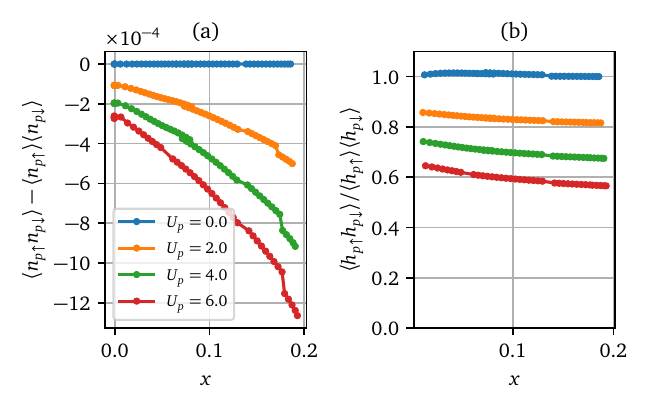}
\caption{(a) Connected double occupancy $\langle n_{p\uparrow}n_{p\downarrow}\rangle-\langle n_{p\uparrow}\rangle\langle n_{p\downarrow}\rangle$ of the oxygen orbitals as a function of hole doping $x$, for $U_p=0,2,4,6$. (b) Normalized double-hole occupancy $\langle h_{p\uparrow}h_{p\downarrow}\rangle/\langle h_{p\uparrow}\rangle\langle h_{p\downarrow}\rangle$, with $h_{p\sigma}=1-n_{p\sigma}$; it equals 1 for uncorrelated holes and 0 when double hole occupancy is fully suppressed. Points with $x<0.01$, where the hole density is too small for the ratio to be meaningful, are omitted.}
\label{fig:DO}
\end{figure}

The weak effect of $U_p$ beyond mean-field has been attributed to the near filling of the oxygen orbitals. This can be made quantitative by examining the oxygen double occupancy. Since the Hartree part of $U_p$ is absorbed in $\tilde\epsilon_p$, the relevant quantity is its connected part, $D_c= \langle n_{p\uparrow}n_{p\downarrow}\rangle-\langle n_{p\uparrow}\rangle\langle n_{p\downarrow}\rangle$, which measures the correlations induced by $U_p$ beyond mean-field.
It is shown in Fig.~\ref{fig:DO}(a). It vanishes at $U_p=0$, as it should, and becomes negative for $U_p>0$, as it should, since the interaction is repulsive. Its magnitude increases with both $U_p$ and doping, but never exceeds about $1.3\times10^{-3}$.

In terms of the hole occupations $h_{p\sigma}=1-n_{p\sigma}$, the connected double occupancy is identical to $\langle h_{p\uparrow}h_{p\downarrow}\rangle-\langle h_{p\uparrow}\rangle\langle h_{p\downarrow}\rangle$, where $\langle h_{p\sigma}\rangle=h/2$ and $h=2-n_p$ is the hole density per oxygen orbital. The natural scale of this quantity is therefore $h^2/4$, which is of order $10^{-3}$ since $h\approx 0.05$--$0.11$. To separate the strength of the correlations from this trivial scale, Fig.~\ref{fig:DO}(b) shows the normalized double-hole occupancy $\langle h_{p\uparrow}h_{p\downarrow}\rangle/\langle h_{p\uparrow}\rangle\langle h_{p\downarrow}\rangle$, equal to 1 for uncorrelated holes and to 0 when two holes are never found on the same oxygen orbital. This ratio is reduced to about 0.84, 0.71 and 0.61 for $U_p=2$, 4 and 6, respectively, and decreases only slightly with doping (from 0.86 to 0.82, 0.74 to 0.68 and 0.65 to 0.57, respectively, between $x\approx0.01$ and $x\approx0.19$). Thus, in relative terms, $U_p$ has a sizeable local effect: at $U_p=6$, it suppresses about 35 to 43\% of the (already rare) double hole occupancy of the oxygen orbitals, the suppression increasing slightly with doping. Note that the two panels of Fig.~\ref{fig:DO} involve the same covariance; the ratio in panel (b) is of order one only because it is normalized by $h^2/4\sim10^{-3}$, whereas the same covariance normalized by the electron occupations $\langle n_{p\uparrow}\rangle\langle n_{p\downarrow}\rangle\approx1$ would differ from 1 by less than about $1.5\times10^{-3}$. The growth in absolute value of the connected double occupancy with doping in Fig.~\ref{fig:DO}(a) does not reflect stronger correlations, but merely the increase of the oxygen hole density, the connected part being approximately proportional to $h^2$.

This explains why $U_p$ has so little effect on the other quantities studied here: although it correlates the oxygen holes substantially, these holes are so few that the energy and spectral weight involved in this correlation are small. Indeed, the interaction energy beyond the Hartree approximation is $U_p\sum_j\left(\langle n^{(p)}_{j\uparrow}n^{(p)}_{j\downarrow}\rangle-\langle n^{(p)}_{j\uparrow}\rangle\langle n^{(p)}_{j\downarrow}\rangle\right)$, i.e., twice $U_p$ times the connected double occupancy per unit cell (two oxygen orbitals). At $U_p=6$ and $x\approx0.19$, where it is largest, it amounts to about $-1.5\times10^{-2}$ per unit cell. This is not obviously negligible compared with the superconducting condensation energy, which is itself small; the fact that the order parameter is essentially unaffected by $U_p$ (Fig.~\ref{fig:OP}) shows that this energy is nevertheless too small, or too weakly dependent on the superconducting state, to influence pairing appreciably. The effect of $U_p$ on observables increases with doping only because the number of oxygen holes does.

\subsection{Effective exchange coupling}

\begin{figure}[!htp]
\centering
\includegraphics[width=\columnwidth]{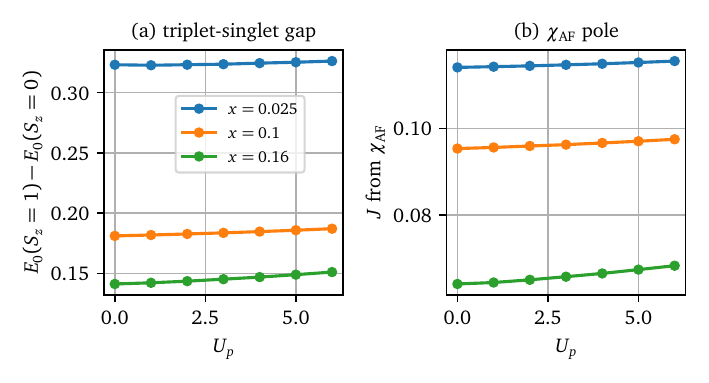}
\caption{Two estimates of the effective exchange coupling $J$ of the Cu impurity model, as a function of $U_p$, for three values of the hole doping $x$: (a) the triplet-singlet gap $E_0(S_z=1)-E_0(S_z=0)$; (b) the location of the lowest prominent pole of the antiferromagnetic dynamic susceptibility $\chi_{\rm AF}(\omega)$. Note the different vertical scales.}
\label{fig:J}
\end{figure}

In a picture where pairing is driven by antiferromagnetic correlations, the effective exchange $J$ sets the scale of the pairing interaction. Figure~\ref{fig:J} shows the two estimates of $J$ defined in Sec.~\ref{sec:model} as a function of $U_p$, for $x=0.025$, $0.1$ and $0.16$. Their values differ significantly: the triplet-singlet gap is larger than the $\chi_{\rm AF}$ pole by a factor of about 2.8, 1.9 and 2.2 at $x=0.025$, 0.1 and 0.16, respectively. As explained above, this is not a contradiction, since neither quantity is guaranteed to be exactly the exchange constant of an effective spin model. Their trends, on the other hand, are remarkably consistent. Both decrease strongly with doping, from 0.32 to 0.14 (gap) and from 0.114 to 0.064 ($\chi_{\rm AF}$ pole) between $x=0.025$ and $x=0.16$ at $U_p=0$, reflecting the weakening of antiferromagnetic correlations by the doped holes. Both increase slowly and almost linearly with $U_p$ at $x=0.025$ and $x=0.1$: by about 1\% at $x=0.025$ and 2--3\% at $x=0.1$ between $U_p=0$ and $U_p=6$. At $x=0.16$, the increase is larger (7\% for both estimates) and slightly faster than linear, but smooth, with no sign of a discontinuity.

It is instructive to compare this behavior with the strong-coupling expansion of the three-band model. At fourth order in $t_{pd}$, the superexchange between neighboring copper spins is~\cite{zhang1988effective,eskes1993superexchange}
\begin{equation}\label{eq:J4}
J^{(4)} = \frac{4t_{pd}^4}{\Delta^2}\left[\frac{1}{U_d} + \frac{2}{2\Delta + U_p}\right]~,
\end{equation}
where $\Delta$ is the charge-transfer energy, i.e., the cost of transferring a hole from a copper orbital to a neighboring oxygen orbital in the atomic limit ($d^9p^6\to d^{10}p^5$). Since the Hamiltonian~\eqref{eq:H} is written in terms of electrons, this cost is $\Delta = (\epsilon_d+U_d) - (\epsilon_p+U_p)$, where $\epsilon_p$ is the bare oxygen level. The expansion is performed about the undoped atomic limit, in which the oxygen orbitals are full ($n_p=2$); Eq.~\eqref{eq:dressed} then gives $\tilde\epsilon_p=\epsilon_p+U_p$, and
\begin{equation}\label{eq:Delta}
\Delta = U_d + \epsilon_d - \tilde\epsilon_p = 11.5~,
\end{equation}
independently of $U_p$: holding $\tilde\epsilon_p$ fixed amounts to holding the charge-transfer energy fixed. The first term comes from virtual processes in which two holes occupy the same copper orbital, the second from processes in which two holes occupy the bridging oxygen orbital; $U_p$ enters only through the latter. The next order brings in the oxygen-oxygen hopping~\cite{eskes1993superexchange}:
\begin{equation}\label{eq:J5}
J^{(5)} = \frac{4t_{pd}^4}{\Delta^2}\left[\frac{8t_{pp}}{U_d\Delta} + \frac{16t_{pp}}{\Delta(2\Delta+U_p)} + \frac{4t_{pp}}{\Delta^2}\right]~.
\end{equation}

\begin{figure}[!htp]
\centering
\includegraphics[width=0.8\columnwidth]{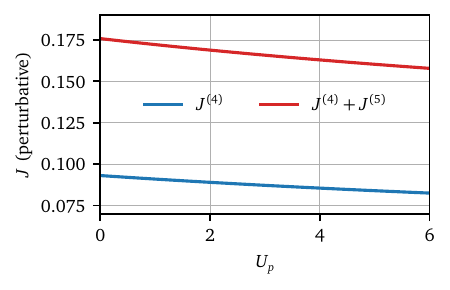}
\caption{Perturbative superexchange as a function of $U_p$, from Eqs.~\eqref{eq:J4} (blue) and \eqref{eq:J4}+\eqref{eq:J5} (red), with the parameters~\eqref{eq:params} and the charge-transfer energy~\eqref{eq:Delta} at fixed $\tilde\epsilon_p=2.5$.}
\label{fig:Jpert}
\end{figure}
\begin{figure*}[!htp]
\centering
\includegraphics[width=\textwidth]{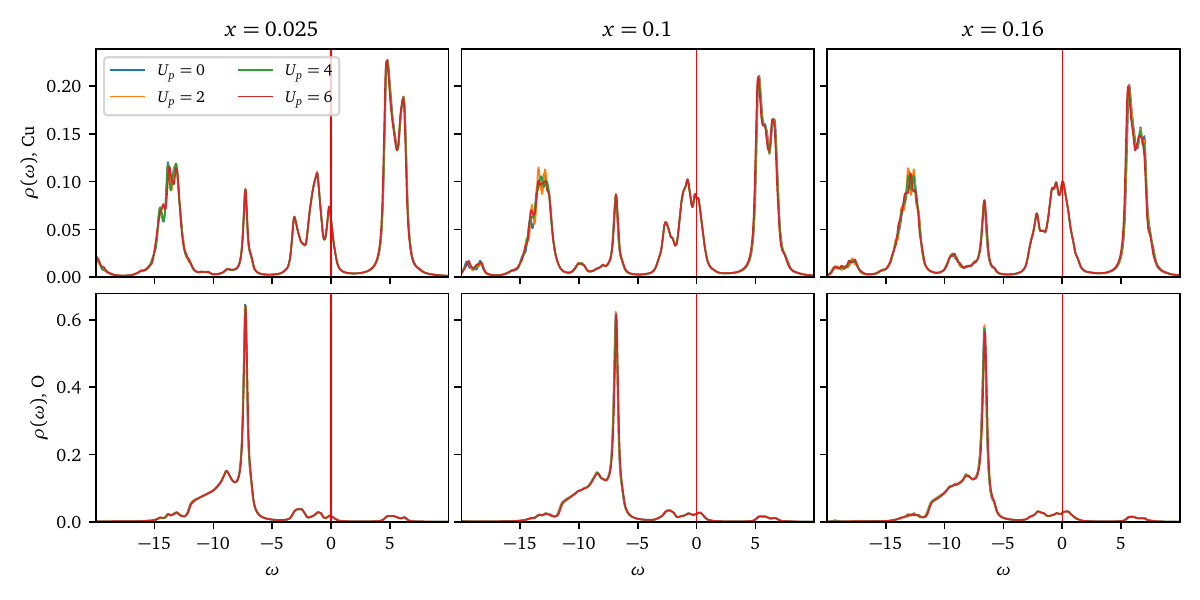}
\caption{Orbital-resolved density of states $\rho(\omega)$ on copper (top) and oxygen (bottom), for $U_p=0,2,4,6$. Left: $x=0.025$; middle: $x=0.1$; right: $x=0.16$. The vertical line marks the Fermi level. A Lorentzian broadening $\eta=0.175$ is used.}
\label{fig:DoS}
\end{figure*}
\begin{figure*}[!htp]
\centering
\includegraphics[width=\textwidth]{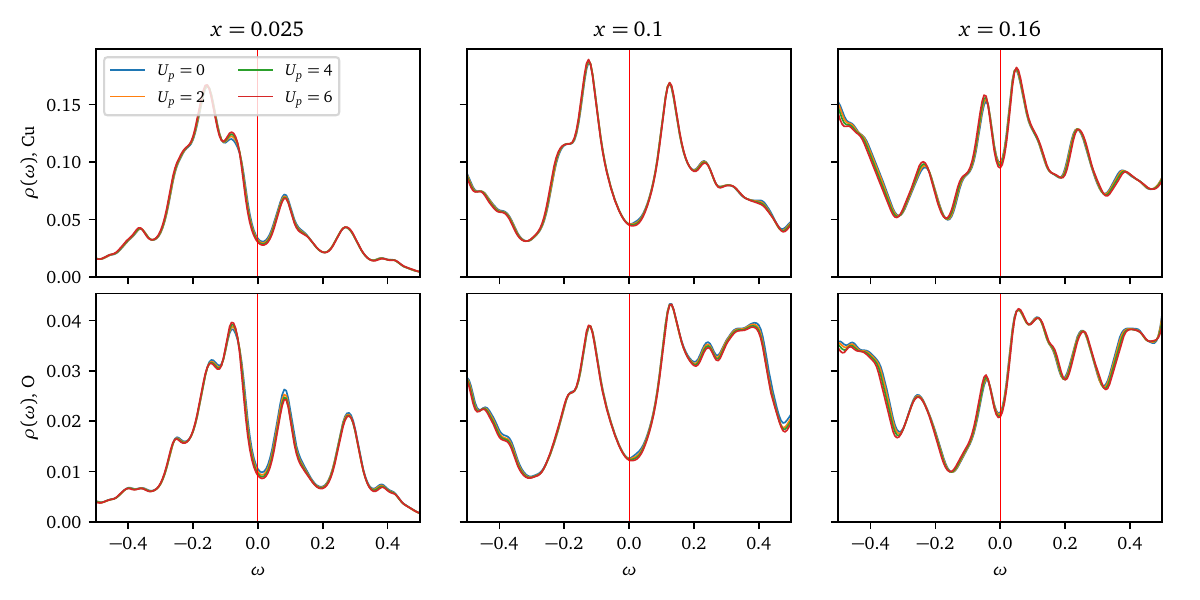}
\caption{Low-energy part ($|\omega|<0.5$) of the orbital-resolved density of states of Fig.~\ref{fig:DoS}, on copper (top) and oxygen (bottom), for $U_p=0,2,4,6$, computed with a smaller Lorentzian broadening $\eta=0.01$. Left: $x=0.025$; middle: $x=0.1$; right: $x=0.16$. The vertical line marks the Fermi level.}
\label{fig:DoS_zoom}
\end{figure*}

Figure~\ref{fig:Jpert} shows Eqs.~\eqref{eq:J4} and \eqref{eq:J5} evaluated with our parameters and with $\Delta$ given by Eq.~\eqref{eq:Delta}. Since the expansion is about the undoped state, it yields the exchange between copper spins at half filling. In the effective $t$--$J$ description of the doped system~\cite{zhang1988effective}, this same $J$ is retained as a doping-independent parameter, the doping dependence of the magnetic correlations arising from the motion of the doped holes, which perturbation theory in this form does not capture. The strong decrease of our $J$ with doping (Fig.~\ref{fig:J}) is of this nature. The meaningful comparison is therefore with our results at the lowest doping, $x=0.025$. At $U_p=0$, the perturbative values, $J^{(4)}\approx 0.093$ and $J^{(4)}+J^{(5)}\approx 0.176$, lie within the range spanned by our two estimates at $x=0.025$ (0.114 from $\chi_{\rm AF}$ and 0.32 from the triplet-singlet gap); given the uncertainty in the definition of $J$ discussed above, only the order of magnitude can be compared. The dependence on $U_p$ is more telling. Since $\Delta$ is fixed, the perturbative expressions predict that $J$ \emph{decreases} with $U_p$, by about 10\% between $U_p=0$ and $U_p=6$, through the denominator $2\Delta+U_p$. By contrast, at $x=0.025$ both of our estimates show a slight \emph{increase}, of about 3\%. This discrepancy is not surprising: Eskes and Jefferson~\cite{eskes1993superexchange} have shown that this perturbation series converges very slowly and is not quantitatively reliable for realistic parameters of the three-band model, the terms involving $t_{pp}$ accounting for about two thirds of the total exchange in exact cluster calculations. Our non-perturbative result indicates that, once the mean-field effect of $U_p$ is absorbed in $\tilde\epsilon_p$, the residual effect of $U_p$ on $J$ is weak and of opposite sign to the naive perturbative expectation.

\subsection{Density of states}

Figure~\ref{fig:DoS} shows the orbital-resolved density of states $\rho(\omega)$ for three dopings. The copper spectrum displays the lower Hubbard band near $\omega\approx -13$, a sharp peak near $\omega\approx -7$ arising from hybridization with the oxygen band, the Zhang--Rice-like band just below the Fermi level, and the upper Hubbard band between $\omega\approx 4.5$ and 7. The oxygen spectral weight is concentrated around $\omega\approx -7$, with a small weight near the Fermi level. Upon doping, spectral weight is transferred from the high-energy features toward the Fermi level, as expected.

The dependence on $U_p$ is very weak: apart from minor changes in the lower Hubbard band of copper, all curves are nearly superimposed. This is consistent with the oxygen orbitals being nearly filled with electrons, so that $U_p$ affects mostly the small fraction of states that carry oxygen holes. 

The Lorentzian broadening used in Fig.~\ref{fig:DoS} ($\eta=0.175$) hides the structure of the spectrum near the Fermi level, which is the part relevant to superconductivity. Figure~\ref{fig:DoS_zoom} therefore shows the low-energy window $|\omega|<0.5$ with a much smaller broadening ($\eta=0.01$). The superconducting gap is clearly visible at all three dopings: the density of states is strongly reduced at $\omega=0$ and is flanked by coherence peaks, located near $\omega\approx\pm0.13$ at $x=0.1$. The copper and oxygen spectra display the same low-energy features, with the oxygen weight smaller by a factor of about 5, as expected from the strong Cu--O hybridization of the Zhang--Rice-like band. Even at this resolution, the dependence on $U_p$ is extremely weak: at $x=0.025$ and $x=0.1$ the curves for $U_p=0$ to 6 are practically indistinguishable, including the position and height of the coherence peaks. Only at $x=0.16$, the highest doping considered, small shifts of some peaks (of order $0.01$ or less) appear, mostly away from the Fermi level, consistent with the growth of the effect of $U_p$ with the oxygen hole density. The low-energy spectrum, including the superconducting gap, is thus essentially unaffected by $U_p$, in agreement with the robustness of the order parameter shown in Fig.~\ref{fig:OP}.

\section{Conclusion}\label{sec:conclusion}

We have studied the effect of the oxygen on-site repulsion $U_p$ on $d$-wave superconductivity in the three-band Hubbard model, using CDMFT with oxygen orbitals included in the impurity cluster. The mean-field part of $U_p$ was absorbed in a fixed dressed oxygen orbital energy $\tilde\epsilon_p$, so as to isolate the effect of $U_p$ beyond mean-field. Over the range $0\le U_p\le 6$, the superconducting order parameter is unaffected in the underdoped regime and near optimal doping, and is only slightly enhanced in the overdoped regime, where the dome extends to slightly larger doping. A larger $U_p$ transfers holes from copper to oxygen at fixed doping and slightly increases the effective exchange coupling $J$, as measured by two independent estimates, while the single-particle density of states is nearly unaffected. This negligible effect of $U_p$ is essentially due to the small hole density on the oxygen orbitals ($h\sim 0.05-0.11$) and even smaller values of the correlations ($\sim 10^{-3}$) compared to the Cu orbitals.

These results justify, a posteriori, the common practice of neglecting $U_p$ in quantum cluster studies of the three-band model, at least for qualitative purposes and in the underdoped regime. Quantitative effects appear in the overdoped regime, where the oxygen hole density is largest. More generally, our results support a common practice of DFT+DMFT studies~\cite{kotliar2006electronic}, in which the local interaction is applied only to a correlated subspace of partially filled orbitals: interactions on orbitals that are filled or nearly filled (or empty or nearly empty), like the oxygen $2p$ orbitals here, have little effect beyond the mean-field (Hartree) shift of their energy, which is precisely what the double-counting correction is meant to account for, since the fluctuations they could induce are suppressed by the small density of holes (or electrons) on these orbitals.

\begin{acknowledgments}
We thank A.-M. S. Tremblay for stimulating discussions.
Computational resources were provided by the Digital Research Alliance of Canada and Calcul Qu\'ebec, as well as by the Institut quantique at Universit\'e de Sherbrooke.
\end{acknowledgments}

\section*{Data Availability Statement}
The data that support the findings of this study are openly available~\cite{zenodo}.
The computer package needed is described in Ref.~\cite{dionne2023pyqcm} and is available on github~\cite{pyqcm_code}.

\section*{AI Use Disclosure}
The authors used Claude Opus 5.5 (Anthropic), through the Claude Code interface, to help write the Python scripts that produce the figures from the numerical data, and to help draft and revise parts of the text. The tool was directed by the authors through specific instructions on the content of each figure and on the points to be made in the text. All AI-generated scripts, figures and text were reviewed, verified against the data and edited by the authors, who take full responsibility for the content of this article. All numerical data were produced by the authors with the \textsc{pyqcm} library; no data were generated by AI.

\appendix
\section{Impurity models}\label{app:impurity}

\begin{figure}[!htp]
\centering
\includegraphics[width=\columnwidth]{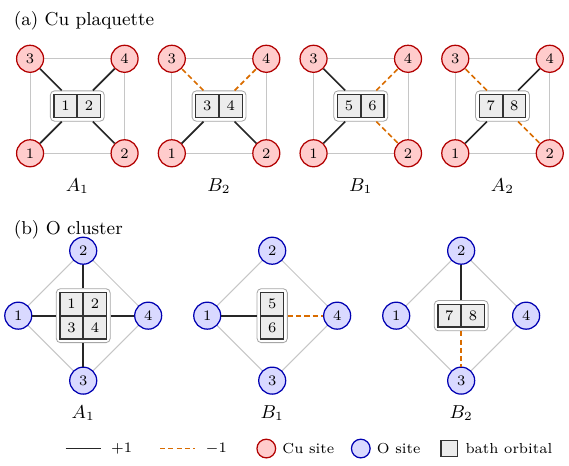}
\caption{Impurity models used for (a) the Cu plaquette and (b) the oxygen clusters. Cluster sites are shown as numbered circles and bath orbitals as numbered squares. Each panel shows the bath orbitals belonging to one irreducible representation of $C_{2v}$ (grouped in a box), and their hybridization with the cluster sites: solid and dashed lines indicate amplitudes of sign $+$ and $-$, respectively, and the absence of a line indicates a vanishing amplitude. Within a given panel, each bath orbital has its own energy and hybridization amplitude. In (b), the central copper site (not shown) lies at the centre of the diamond.}
\label{fig:baths}
\end{figure}

Each of the three clusters of Fig.~\ref{fig:cluster} defines an impurity problem made of its 4 sites and of 8 bath orbitals, illustrated in Fig.~\ref{fig:baths}. In both cases, the bath orbitals are organized according to the irreducible representations of the point group $C_{2v}$ of the cluster, generated by the mirrors $x\to-x$ and $y\to-y$: the bath Hamiltonian is diagonal, and each bath orbital is hybridized with the cluster sites with amplitudes compatible with its symmetry. Superconductivity is allowed through anomalous (pairing) hybridizations between the cluster sites and the bath orbitals, with the same symmetry patterns.

The choice of bath couplings is dictated by symmetry. The point group of the model is $C_{4v}$, and each of the three clusters is invariant under the operations of $C_{4v}$ about its own center (the center of the plaquette for the Cu cluster, the central copper site for the oxygen clusters). The impurity model must preserve this symmetry in the normal state, but it must also be able to describe its spontaneous breaking in the superconducting state, whose gap function belongs to the $B_1$ ($d_{x^2-y^2}$) irreducible representation of $C_{4v}$. Accordingly, the bath couplings are chosen such that the normal part of the impurity Hamiltonian is invariant under $C_{4v}$, whereas its anomalous part transforms according to the $B_1$ representation of $C_{4v}$. The same is then true of the hybridization function $\Gammav(\omega)$: its normal part is invariant under $C_{4v}$ and its anomalous part belongs to $B_1$.

The impurity models are nevertheless formulated in terms of the subgroup $C_{2v}$ of $C_{4v}$, generated by the mirrors $x\to-x$ and $y\to-y$. This is the residual symmetry of the system in the $d$-wave superconducting state, since a $d_{x^2-y^2}$ gap function is invariant under these two mirrors. It is also the symmetry group used by the exact-diagonalization solver to block-diagonalize the impurity Hamiltonian. The reader should take care not to confuse the irreducible representations of $C_{4v}$ with those of $C_{2v}$, which carry the same names. Upon restriction to $C_{2v}$, the representations $A_1$ and $B_1$ of $C_{4v}$ both become $A_1$, $A_2$ and $B_2$ both become $A_2$, and the two-dimensional representation $E$ splits into $B_1\oplus B_2$. In particular, the gap function, which belongs to $B_1$ in $C_{4v}$, is fully symmetric ($A_1$) in $C_{2v}$. In what follows, we always specify the group to which a representation refers.

A bath orbital belonging to a representation $\Gamma$ of $C_{4v}$ can only be hybridized (normal part) with the combination of cluster sites belonging to the same representation $\Gamma$. An anomalous coupling between this bath orbital and a combination of cluster sites belonging to $\Gamma'$ transforms according to $\Gamma\otimes\Gamma'$, and is allowed only if this product contains the $B_1$ representation of $C_{4v}$.

For the Cu plaquette, we use the same impurity model as in Refs.~\cite{foley2019coexistence,stcyr2025,kowalski2021oxygen}: two bath orbitals in each of the four irreducible representations $A_1$, $A_2$, $B_1$ and $B_2$ of $C_{2v}$, each hybridized with all four Cu sites [Fig.~\ref{fig:baths}(a)]. The four sites of the plaquette transform according to the representation $A_1\oplus B_2\oplus E$ of $C_{4v}$, which becomes $A_1\oplus A_2\oplus B_1\oplus B_2$ in $C_{2v}$. The $A_1$ and $A_2$ bath orbitals of $C_{2v}$ thus belong to the $A_1$ and $B_2$ representations of $C_{4v}$, respectively, whereas the $B_1$ and $B_2$ bath orbitals of $C_{2v}$ together form the representation $E$ of $C_{4v}$; the parameters of the latter are therefore related by a $C_4$ rotation. Since $A_1\otimes A_1=B_2\otimes B_2=A_1$, $A_1\otimes B_2=B_2$, $A_1\otimes E=B_2\otimes E=E$ and $E\otimes E=A_1\oplus A_2\oplus B_1\oplus B_2$, the $E$ representation of $C_{4v}$ is the only possibility for the anomalous couplings. Anomalous hybridizations are therefore allowed only for the $B_1$ and $B_2$ bath orbitals of $C_{2v}$, with opposite signs in the two channels, as required for the $B_1$ component of $E\otimes E$, which transforms like $x^2-y^2$.
We stress that this impurity model---the number of bath orbitals, their symmetry assignment, and the set of normal and anomalous bath parameters---is precisely the one used for the Cu plaquette in the CDMFT studies of Kowalski \textit{et al.}~\cite{kowalski2021oxygen} and St-Cyr and S\'en\'echal~\cite{stcyr2025} on the Emery model, and by Foley \textit{et al.}~\cite{foley2019coexistence} on the one-band Hubbard model.

The oxygen clusters call for a different bath, since their four sites do not transform like the Cu sites under the point group: sites 1 and 4 (resp.\ 2 and 3) are the two oxygens on the $x$ (resp.\ $y$) axis of the central copper site [Fig.~\ref{fig:baths}(b)]. These four sites transform according to the representation $A_1\oplus B_1\oplus E$ of $C_{4v}$, which becomes $2A_1\oplus B_1\oplus B_2$ in $C_{2v}$: no combination of the cluster sites has $A_2$ symmetry in $C_{2v}$, and no $A_2$ bath orbital is needed. We therefore use four $A_1$ bath orbitals, hybridized equally with all four oxygen sites, two $B_1$ orbitals, hybridized only with the two oxygens on the $x$ axis, with opposite amplitudes, and two $B_2$ orbitals, hybridized likewise with the two oxygens on the $y$ axis. Anomalous hybridizations are allowed in the $B_1$ and $B_2$ channels, with independent amplitudes. The bath parameters of the oxygen clusters are independent of those of the Cu cluster.

For the oxygen clusters, the symmetry analysis allows more anomalous couplings than for the Cu plaquette. Since $A_1\otimes B_1=B_1\otimes A_1=B_1$ and $E\otimes E\ni B_1$, anomalous couplings are possible for bath orbitals in the $A_1$, $B_1$ and $E$ representations of $C_{4v}$, which become the $A_1$, $A_1$, and $B_1\oplus B_2$ representations of $C_{2v}$, respectively. In this work, we have retained only the anomalous couplings in the $B_1$ and $B_2$ channels of $C_{2v}$ (the $E$ representation of $C_{4v}$), and neglected those in the $A_1$ channel of $C_{2v}$. We believe that this makes no difference to our conclusions, given that the anomalous couplings of the oxygen impurity model are found to be weak in all our solutions.


%

\end{document}